\documentclass[11pt]{article}
\usepackage[utf8]{inputenc}
\usepackage[english]{babel}
\usepackage{graphicx} 
\usepackage{amsmath}
\usepackage{amssymb}
\usepackage{graphicx}
\usepackage{float}
\usepackage{caption}
\usepackage{amsthm}
\usepackage{xcolor}
\usepackage{tabu}
\usepackage{fullpage}
\usepackage{hyperref}
\hypersetup{
    colorlinks,
    linkcolor={red!50!black},
    citecolor={blue!50!black},
    urlcolor={blue!80!black}
}
\usepackage{cleveref}
\usepackage{xspace}
\usepackage{thm-restate}

\iffalse
\renewbibmacro*{doi+eprint+url}{
    \printfield{doi}
    \newunit\newblock
    \iftoggle{bbx:eprint}{
        \usebibmacro{eprint}
    }{}
    \newunit\newblock
    \iffieldundef{doi}{
        \usebibmacro{url+urldate}}
        {}
    }
\fi

\theoremstyle{plain}
\newtheorem{theorem}{Theorem}
\newtheorem{lemma}[theorem]{Lemma}

\theoremstyle{definition}

\title{A Simple $3$-Query Locally Correctable Linear Code Over Arbitrary Fields }

\author{Jack Stade}
\date{December 2026}

\begin{document}

\maketitle

\begin{abstract}
We show the existence of constant-query locally-correctable linear codes with super-constant dimension over arbitrary fields. For an arbitrary abelian group $G$ and integer $n$, we show that the homogeneous degree-one code consisting of maps $\{0, \dots, 5n-1\}^n\rightarrow G$ is $(3, \frac{1}{60})$-locally correctable. When $G$ is the additive group of a field $\mathbb{F}$, this code is linear over $\mathbb{F}$. Barak, Dvir, Yehudayoff, and Wigderson [STOC '11] have shown that $(2, \Omega(1))$-locally correctable linear codes with super-constant dimension do no exist over $\mathbb{R}$, so the upper bound of $3$ queries is tight. 
\end{abstract}

\section{Introduction}

Let $G$ be an abelian group. A code over $G$ is a subset $\mathcal{C}\subseteq G^m$ that is a subgroup of $G^m$. If $G$ is the additive group of a field $\mathbb{F}$, then we say that $\mathcal{C}$ is a linear code if it is an $\mathbb{F}$-vector space. The dimension of a linear code $\mathcal{C}$ is its dimension as a $\mathbb{F}$-vector space.

We can view $G^m$ as consisting of maps $[m]\rightarrow G$. Given two maps $f, g: [m]\rightarrow G$, we let $\delta(f, g)$ be the fraction of indices in $[m]$ where $f$ and $g$ disagree. We say that $f$ and $g$ are $\epsilon$-close if $\delta(f, g)\le \epsilon$, and $\epsilon$-far if $\delta(f, g)>\epsilon$. We say that $f$ is $\epsilon$-close (resp. $\epsilon$-far) from $\mathcal{C}$ if, letting $g$ be the element of $\mathcal{C}$ closest to $f$, we have $\delta(f, g)\le \epsilon$ (resp. $\delta(f, g)>\epsilon$).

Given a code $\mathcal{C}\subseteq G^m$ over $G$, a $(q, \delta)$-local corrector for $\mathcal{C}$ is a randomized process that takes as input a string $\widetilde{f}\in G^m$ and and index $i\in [m]$. The process (non-adaptively) queries $\widetilde{f}$ in at most $q$ positions, then outputs an element of $G$. If there is some codeword $f\in \mathcal{C}$ such that $\delta(f, \widetilde{f})\le \delta$, then for each input $i$ the corrector should output $f(i)$ at least $\frac34$ of the time. A code is said to be $(q, \delta)$-locally correctable if such a corrector exists. 

We construct, for any $n$ and any field $\mathbb{F}$, a linear code over $\mathbb{F}$ of dimension $n$ that is $(3, \frac{1}{60})$-locally correctable. 

\subsection{Background and Related Work}

Some known lower bounds for linear locally-correctable codes that hold over $\mathbb{R}$ specifically. Barak, Dvir, Widgerson and Yehudayoff \cite{BDYW2011} show that there are no $(\Omega(1), 2)$-locally correctable linear codes over fields of characteristic $0$. Bafna, Srinivasan, and Sudan \cite{BSS2020} show that the degree-one code $\{0, 1\}^n\rightarrow \mathbb{R}$ requires $\Omega(\log(n))$ queries to be corrected. Dvir, Saraf, and Widgerson \cite{DSW2017} show that if $\mathcal{C}$ is a $(3, \frac{1}{100})$-locally correctable linear code over $\mathbb{R}$ of dimension $d$, then it has block size at least $m\ge \Omega(d^{2+\alpha})$ for some positive constant $\alpha$.

On the positive side, it is known that the degree-one code $\subseteq[\{0, 1\}^n\rightarrow G]$ can be locally corrected with $\mathcal{O}(\log(n))$ queries for any abelian group $G$ \cite{ABPSS2024}. This can be extended to show that the degree-$d$ code $\subseteq[\{0, 1\}^n\rightarrow G]$ can be locally corrected with $\mathcal{O}_d(\log(n))$ queries \cite{ABPSS2025}.

Stade \cite{Stade2026} constructs an assignment tester for polynomial systems of constraints over $\mathbb{R}$. Assignment testers are closely related to (and often constructed from) locally correctable codes. The assignment tester in \cite{Stade2026} is built on a linear code over $\mathbb{R}$ that satisfies a weaker notion of local correctability, where only some of the indices can be corrected.

Local correctability is closely related to the notions of local decodeability and local testability. Given a linear code $\mathcal{C}\subseteq \mathbb{F}^m$ of dimension $n$ and a parameterization $\mathbb{F}^n\rightarrow \mathcal{C}$ of that code, we say that the code is $(q, \delta)$-locally decodeable if there is a randomized process that takes as input an index $i\in [n]$, queries a string $\widetilde{f}\in \mathbb{F}^m$ in $q$ locations, and outputs an element of $\mathbb{F}$. If $\widetilde{f}$ is $\delta$-close to some $f\in \mathcal{C}$, then the process should output the $i$th bit of a string in $\mathbb{F}^n$ that maps to $f$ with probability at least $\frac34$.

A code $\mathcal{C}\subseteq G^m$ is called $(q, \delta)$-locally testable if there is a randomized process that queries a string $\widetilde{f}\in G^m$ in $q$ locations and decides to either accept or reject the string. Strings in $\mathcal{C}$ should be always be accepted, and strings that are $\delta$-far from $\mathcal{C}$ should be rejected with probability at least $\frac12$. 

There are known constructions of linear locally testable codes \cite{ASS2023} and locally decodeable codes (folklore, see \cite{DSW2017}) over arbitrary fields. Recently (and concurrently to this work), Dvir \cite{Dvir2026} gave a construction of constant-query locally codes over arbitrary characteristic-$0$ fields. For every integer $n$, characteristic-$0$ field $\mathbb{F}$, and $q\ge 3$, he constructs a $(q, \frac{1}{8q})$-locally correctable linear code with dimension $n$ over $\mathbb{F}$. Larger values of $q$ yield codes with smaller block sizes.

\subsection{Our Results}

The code we use is homogeneous degree-one code over a finite grid. For an abelian group $G$ and a domain $\{0, \dots, k-1\}^n$, this code consists of those maps $f:\{0, \dots, k-1\}^n\rightarrow G$ that can be written:

\[f(x_1, \dots, x_n)=\sum_{i=1}^nx_ic_i\]

\noindent for some elements $c_1, \dots, c_n$ of $G$.

When $k=2$, this is almost the same as the code studied in \cite{ABPSS2024}, which is known to be locally correctable with $\mathcal{O}(\log(n))$ queries (and is known to require roughly that many queries). We achieve constant queries by allowing $k$ to grow as a function of $n$.

In the next section, we show that, when $k=5n$, the homogenous degree-one code is $(\frac1{60}, 3)$-locally correctable. If $G$ is the additive group of a field $\mathbb{F}$, then the homogeneous degree-one code is linear over $\mathbb{F}$.

Compared to the recent construction by Dvir \cite{Dvir2026}, our construction is significantly simpler. A lot of the complexity in \cite{Dvir2026} comes from the $q>3$ cases, but even the $q=3$ instance seems to be more complicated than our construction. 

\section{Local Correctability}\label{sec:correctability}

Fix some integer $k\ge 3$ and consider the homogeneous degree-one code $\mathcal{C}\subseteq[\{0, \dots, k-1\}^n\rightarrow G]$. Given some $\widetilde{f}: \{0, \dots, k-1\}^n\rightarrow G$ that is close to some $f\in \mathcal{C}$ and an index $\mathbf{x}\in \{0, \dots, k-1\}^n$, we want to guess the value of $f(\mathbf{x})$ based on $3$ queries to $\widetilde{f}$. 

The corrector chooses $3$ points $\mathbf{y}$, $\mathbf{z}$ and $\mathbf{w}$ in $\{0, \dots, k-1\}^n$ such that:

\[\mathbf{x}=\mathbf{y}-(k-1)\mathbf{z}+k\mathbf{w}=\mathbf{y}+\mathbf{z}+k(\mathbf{w}-\mathbf{z})\]
It then guesses that $f(\mathbf{x})=\widetilde{f}(\mathbf{y})-(k-1)\widetilde{f}(\mathbf{z})+k\widetilde{f}(\mathbf{w})$. 

We want to sample $\mathbf{x}, \mathbf{y}, \mathbf{z}$, and $\mathbf{w}$ satisfying $\mathbf{x}=\mathbf{y}-(k-1)\mathbf{z}+k\mathbf{w}$. We do this coordinate-by-coordinate. Given $x\in \{0, \dots, k-1\}$, we first choose $z$ uniformly at random in $\{0, \dots, k-1\}$. Then, we choose the unique $y\in \{0, \dots, k-1\}$ such that $y+z\equiv x(\text{mod } k)$. So now either $y+z=x$ or $y+z=x+k$. If $y+z=x$, then we choose $w=z$. Otherwise, if $y+z=x+k$, then we choose $w=z-1$. Note that, if $z=0$, then the unique $y$ with $y+z\equiv x(\text{mod }k)$ is $y=x$. So we never choose $w=z-1$ when $z=0$, ensuring that $w\in \{0, \dots, k-1\}$. This process picks $y, z$ and $w$ with $x=y+z+k(w-z)$. We repeat this process for each coordinate independently to get $\mathbf{y}, \mathbf{z}$ and $\mathbf{w}$ in $\{0, \dots, k-1\}^n$ with $\mathbf{x}=\mathbf{y}+\mathbf{z}+k(\mathbf{w}-\mathbf{z})$.

The key observation is that $\mathbf{y}$, $\mathbf{z}$, and $\mathbf{w}$ are all at least close to being uniform random variables in $\{0, \dots, k-1\}^n$, so it is likely that $f$ and $\widetilde{f}$ agree on $\mathbf{y}, \mathbf{z}$, and $\mathbf{w}$. When this happens, we correctly decode $f(\mathbf{x})$.

\begin{lemma}\label{lem:correctorcalc}
Let $\widetilde{f}:\{0, \dots, k-1\}^n\rightarrow G$ be $\epsilon$-close to some codeword $f\in \mathcal{C}$. Then for any $\mathbf{x}$, the process described above returns $f(\mathbf{x})$ with probability at least $\left(\frac{k-1}{k}\right)^n-3\epsilon$.
\end{lemma}

\begin{proof}
Let $S\subseteq \{0, \dots, k-1\}^n$ be the set of points on which $\widetilde{f}$ and $f$ agree. By assumption, $S$ contains at least $(1-\epsilon)k^n$ points.

We notice that $\mathbf{z}$ and $\mathbf{y}$ are each distributed uniformly over $\{0, \dots, k-1\}^n$ (though $\mathbf{z}$ and $\mathbf{y}$ are not independent). So $\mathbf{z}\in S$ with probability at least $1-\epsilon$, and $\mathbf{y}\in S$ with probability at least $1-\epsilon$. 

It remains to calculate the probability that $\mathbf{w}\in S$. Consider a single coordinate $i$. When $z_i$ is $\le x_i$, we set $w_i=z_i$. When $z_i$ is $>x_i$, we set $w_i=z_i-1$. So for each $u\in \{0, \dots, k-2\}$, there is at least one value of $z_i$ that yields $w_i=z_i$. So $\mathbb{P}[z_i=u]\ge\frac{1}{k}$ for $u\in \{0, \dots, k-2\}$.

The coordinates of $\mathbf{w}$ are chosen independently of each other, so for any $\mathbf{u}\in \{0, \dots, k-2\}^n$, the probability that $\mathbf{w}=\mathbf{u}$ is at least $\left(\frac{1}{k}\right)^n$. Now $\{0, \dots, k-2\}^n$ contains at least $(k-1)^n-\epsilon k^{n}$ points from $S$, so $\mathbf{w}$ is in $S$ with probability at least $\left(\frac{k-1}{k}\right)^n-\epsilon$.

Combined, we have that $\mathbf{y}, \mathbf{z}$ and $\mathbf{w}$ are in $S$ simultaneously with probability at least $\left(\frac{k-1}{k}\right)^n-3\epsilon$. When this happens, we have $f(\mathbf{x})=\widetilde{f}(\mathbf{y})-(k-1)\widetilde{f}(\mathbf{z})+k\widetilde{f}(\mathbf{w})$, and we output $f(\mathbf{x})$ correctly.
\end{proof}

\begin{theorem}\label{thm:correctability}
For a abelian group $G$, the homogeneous degree-one code $\mathcal{C}\subseteq [\{0, \dots, 5n-1\}^n\rightarrow G]$ is $(3, \frac{1}{60})$-locally correctable. 
\end{theorem}

\begin{proof}
Set $k=5n$ and consider some $\widetilde{f}$ which is $\frac1{60}$-close to some $f\in \mathcal{C}$. By \Cref{lem:correctorcalc}, we know that, for any $\mathbf{x}$, the corrector correctly decodes $f(\mathbf{x})$ with probability at least:

\[\left(\frac{5n-1}{5n}\right)^n-3\cdot\frac{1}{60}\ge 1-\frac{1}{5}-\frac{1}{20}=\frac{3}{4}\]
\end{proof}

\bibliographystyle{alphaurl}
\bibliography{bib}

\end{document}